\documentclass[aps,prb,twocolumn,superscriptaddress,longbibliography]{revtex4-2}
\usepackage{epsfig}
\usepackage{graphics}
\usepackage{hyperref}
\usepackage{xcolor}
\usepackage{amsmath,amssymb,bbold,bm}
\usepackage{mathdots}
\usepackage{mathtools}
\usepackage{cancel}
\usepackage{comment}
\usepackage{currfile}
\usepackage{simplewick}
\usepackage{color}
\usepackage[version=4]{mhchem}
\usepackage{units}
\newcommand{\Tr}{\mathrm{Tr}}
\newcommand{\smb}{\ce{SmB6}}

\newcommand{\dg}{^{\dagger}}
\newcommand{\beq}{\begin{equation}}
\newcommand{\eeq}{\end{equation}}
\newcommand{\bea}{\begin{eqnarray}}
\newcommand{\eea}{\end{eqnarray}}
\newcommand{\bk}{{\bf k}}
\newcommand{\pv}[1]{\textcolor{red}{#1}}
\newcommand{\pc}[1]{\textcolor{blue}{#1}}
\newcommand{\pmat}[1]{\begin{pmatrix}#1\end{pmatrix}}

\usepackage[USenglish]{babel}
\begin{document}

\title{Dielectric Constant of a Kondo Insulator}
\author{Ari Wugalter}
\affiliation{Center for Materials Theory, Rutgers University, Piscataway, New Jersey, 08854, USA}
\author{Pavel A. Volkov}
\affiliation{Department of Physics and Astronomy, U. Connecticut, Storrs, Connecticut, 06269, USA}
%
\author{Piers Coleman}
\affiliation{Center for Materials Theory, Rutgers University, Piscataway, New Jersey, 08854, USA}
\affiliation{Hubbard Theory Consortium, Department of Physics, Royal Holloway, University of London, Egham, Surrey TW20 0EX, UK}
\date{\today}

\begin{abstract}
Measurements of the dielectric constant in the Kondo insulator \smb\ show a huge value of $\varepsilon \approx 600$. We used the single channel Kondo lattice at half-filling as a model for Kondo insulators, and developed a controlled large-N mean field theory for it. Within this mean field theory, we calculate the transverse conductivity and obtain an analytic estimate of the dielectric constant in terms of the conduction-band plasma frequency and direct hybridization gap. Building on earlier hybridized-band calculations of the dielectric response, we compare the electric and orbital magnetic responses. We have also calculated the magnetic permeability, which completely originates from orbital currents in the system (Landau diamagnetism), and show it to be a small correction to the speed of light.  In the second half of the paper, we extend these calculations to a topological Kondo insulator, introducing valence fluctuations to allow a continuous passage through the topological quantum critical point where band inversion occurs.  We calculate the dielectric response near the band inversion and recover the established logarithmic Dirac diamagnetic singularity in the same quasiparticle description.     
\end{abstract}


\maketitle

\section{Introduction}
\subsection{Kondo insulators as the parent state of heavy fermions}

For more than fifty years, Kondo insulators have provided a setting in which to study the formation of coherent electronic states from a lattice of local moments\cite{menth_prl1968,mott_1974}. In an ordinary band insulator, the chemical potential lies between filled valence  and empty conduction bands. A Kondo insulator instead develops from a partially filled conduction band coupled to localized spins. At low temperatures, coherent Kondo screening produces heavy electronic quasiparticles and opens a hybridization gap. When the lower hybridized band is filled, the resulting state is insulating. In this sense, the Kondo insulator is a parent state of heavy-fermion matter: moving the chemical potential into one of its hybridized bands produces a heavy Fermi liquid\cite{Coleman2015}.

The recognition that an odd-parity hybridization can also produce a topologically nontrivial band structure has renewed interest in these materials\cite{dzero2010}. Their dielectric response raises a complementary question. How strongly can an insulator polarize when its gap is generated by the same correlations that produce heavy quasiparticles? Low-energy spectroscopy of \smb\ reports a dielectric permittivity of order $600$\cite{Dressel1999}. Such a large response motivates an examination of the intrinsic polarization associated with the hybridization gap, separately from the effects of thermally activated carriers, impurities, and other low-energy excitations.

The electrodynamics of heavy electrons has a substantial theoretical history. Millis and Lee developed a large-orbital-degeneracy treatment of the Anderson lattice and calculated its dynamical response\cite{millislee}. Millis, Lavagna, and Lee subsequently examined plasma oscillations in heavy-fermion materials\cite{plasmon}. These studies establish the importance of both coherent hybridization and charge dynamics. Here we focus on the insulating limit and ask whether the virtual interband transitions of a minimal Kondo-lattice model can account for a large dielectric constant. We also compare the electric response with the orbital magnetic susceptibility, to determine whether the enhancement of the dielectric constant is accompanied by an analogous enhancement of orbital magnetism.

Earlier work already connects the dielectric response of insulators to quantum geometry. Komissarov, Holder, and Queiroz showed that the intrinsic electronic capacitance is governed by the quantum metric weighted by inverse interband excitation energies~\cite{Komissarov2024}. Onishi and Fu developed complementary connections between quantum weight, quantum geometry, and dielectric response~\cite{Onishi2025}, as well as general relations between excitation gaps and the dielectric constant~\cite{Onishi2024Gap}. The connection between polarization fluctuations, localization and optical response was developed earlier by Souza, Wilkens and Martin~\cite{Souza2000}. Applied to the hybridized bands of a Kondo insulator, this viewpoint associates a large polarizability with the rapid change of the occupied Bloch states near the avoided crossing, where the direct gap is smallest. The conventional hybridization mechanism for a large dielectric constant also has a direct precedent. In Appendix A of Ref.~\cite{Skinner2019}, Skinner numerically evaluated the long-wavelength interband density response of a hybridized two-band model with dispersive light and heavy bands, obtaining an electronic dielectric constant of order $10^3$ for parameters appropriate to \smb. Thus the ability of hybridized bands to produce a large dielectric constant is already established.

Here we develop an analytic treatment of the dielectric constant of a Kondo lattice with fixed local-moment occupancy, using the uniform large-$N$ saddle point of the single-channel model. For a local hybridization $V$ and a conduction-band transport density of states that varies slowly across the direct gap $2V$, we obtain
\begin{equation}
\varepsilon_r(0)-1=\frac{(\hbar\omega_p)^2}{6V^2},
\label{eq:main-dielectric}
\end{equation}
where $\omega_p$ is the plasma frequency of the unhybridized conduction band. The small hybridization gap therefore permits a large electric polarization even though the zero-temperature dc conductivity vanishes. By contrast, in the isotropic parabolic-band approximation the orbital susceptibility approaches the ordinary conduction-band Landau value when $V$ is small compared with the bandwidth. The two responses probe different moments of the interband spectrum and need not share the same enhancement.

Sections I--III develop this conventional, local-hybridization calculation. We use SI electromagnetic units and distinguish the direct optical gap from the smaller indirect gap controlling thermal activation. Our calculation describes the clean electronic contribution at the mean-field level. Additional bands, lattice polarization, and in-gap states must be considered separately in a quantitative comparison with a specific material. The momentum-dependent hybridization relevant to a topological Kondo insulator is considered in Sec. IV.

\subsection{Large-$N$ mean-field theory for a Kondo insulator}
\label{sec:largeN}

We start from the spin-$\tfrac12$ Kondo lattice,
\begin{equation}
H_{\rm KL}=\sum_{\mathbf k\alpha}\epsilon_{\mathbf k}c^\dagger_{\mathbf k\alpha}c_{\mathbf k\alpha}
+J_K\sum_i\mathbf s_i\cdot\mathbf S_i,
\end{equation}
where $\mathbf s_i=\tfrac12\sum_{\alpha\beta}c^\dagger_{i\alpha}\boldsymbol\sigma_{\alpha\beta}c_{i\beta}$, $J_K>0$, and $\epsilon_{\mathbf k}$ is measured relative to the chemical potential. Rather than specialize to a particular lattice dispersion, we take a particle-hole-symmetric conduction band with half-bandwidth $D$. The electromagnetic response below is evaluated per unit volume in three dimensions.

A controlled saddle-point description follows by extending the spin index to $\alpha=1,\ldots,N$ and using the Coqblin--Schrieffer Hamiltonian
\begin{equation}
H_{\rm CS}=\sum_{\mathbf k\alpha}\epsilon_{\mathbf k}c^\dagger_{\mathbf k\alpha}c_{\mathbf k\alpha}
+\frac{J_K}{N}\sum_{i\alpha\beta}c^\dagger_{i\alpha}c_{i\beta}S_{\beta\alpha}(i).
\end{equation}
The local spins are represented by Abrikosov fermions,
\begin{equation}
S_{\alpha\beta}(i)=f^\dagger_{i\alpha}f_{i\beta}-\frac{Q}{N}\delta_{\alpha\beta},
\qquad \sum_\alpha f^\dagger_{i\alpha}f_{i\alpha}=Q.
\label{eq:constr}
\end{equation}
We hold $Q/N$ fixed as $N\to\infty$ and choose $Q/N=1/2$ for the particle-hole-symmetric insulator. The density term generated by the exchange can be absorbed into the conduction chemical potential.

Decoupling the exchange in the hybridization channel gives $Z=\int\mathcal D[\bar c,c,\bar f,f,\bar V,V,\lambda]\exp(-S)$, with
\begin{align}
S={}&\int_0^\beta d\tau\,\Biggl\{
\sum_{\mathbf k\alpha}\bar c_{\mathbf k\alpha}(\partial_\tau+\epsilon_{\mathbf k})c_{\mathbf k\alpha}
\nonumber\\
&+\sum_{i\alpha}\bar f_{i\alpha}(\partial_\tau+\lambda_i)f_{i\alpha}
\nonumber\\
&+\sum_{i\alpha}(\bar V_i\bar c_{i\alpha}f_{i\alpha}+V_i\bar f_{i\alpha}c_{i\alpha})
\nonumber\\
&+\sum_i\left(\frac{N|V_i|^2}{J_K}-\lambda_iQ\right)\Biggr\}.
\label{eq:KLact}
\end{align}
Here imaginary time has inverse-energy units, $\beta=(k_BT)^{-1}$, and $\lambda_i$ enforces the constraint in Eq. \eqref{eq:constr}. Integrating out the fermions produces an effective action proportional to $N$. Its stationary point is therefore the leading term of the large-$N$ expansion. We take a spatially uniform saddle, choose the phase of $V$ so that $V$ is real, and write $\lambda_i=\lambda$.

In the basis $\psi_{\mathbf k\alpha}=(c_{\mathbf k\alpha},f_{\mathbf k\alpha})^\top$, the mean-field Hamiltonian is
\begin{equation}
h_{\mathbf k}=\frac{\epsilon_{\mathbf k}+\lambda}{2}\mathbb1
+V\tau_1+\frac{\epsilon_{\mathbf k}-\lambda}{2}\tau_3,
\end{equation}
where the Pauli matrices act in conduction--$f$ space. Its eigenvalues are
\begin{equation}
E^{\pm}_{\mathbf k}=\frac{\epsilon_{\mathbf k}+\lambda}{2}
\pm\sqrt{\frac{(\epsilon_{\mathbf k}-\lambda)^2}{4}+V^2}.
\end{equation}
At particle-hole symmetry $\lambda=0$ and the chemical potential lies at zero energy. The lower band is filled and the upper band is empty at $T=0$. The minimum direct separation is $2V$, whereas the full indirect gap for a band extending from $-D$ to $D$ is
\begin{equation}
E_g^{\rm ind}=\sqrt{D^2+4V^2}-D\simeq\frac{2V^2}{D}.
\end{equation}
Neglecting thermal carriers requires temperatures below the activation scale, $k_BT\ll E_g^{\rm ind}/2$.

The matrix Green function is $\mathbb G(z,\mathbf k)=(z-h_{\mathbf k})^{-1}$. Its conduction component is
\begin{align}
G_c(z,\mathbf k)
&=\frac12\Tr[(\mathbb1+\tau_3)\mathbb G(z,\mathbf k)]\nonumber\\
& = \frac{1}{(z-\epsilon_{\mathbf k}) - \frac{V^2}{z-\lambda}}.
\cr
&=\frac{z-\lambda}{(z-E^+_{\mathbf k})(z-E^-_{\mathbf k})}.
\label{eq:Gc}
\end{align}
where the trace  is only over the two orbital components. We set $\lambda=0$ in the response calculations below, {guaranteeing an insulating ground-state.}

The value of the hybridization $V$ should be determined self-consistently from energy minimization. In situations where the Kondo temperature is small compared with the band width, we can model a Kondo insulator with a constant conduction density of states $\rho_0$ per flavor per site. The zero-temperature   free energy is then
\begin{equation}
\frac{F}{NN_s}=\rho_0\int_{-D}^{D}d\epsilon\,
\left(\frac{\epsilon}{2}-\sqrt{\frac{\epsilon^2}{4}+V^2}\right)+\frac{V^2}{J_K}.
\end{equation}
With $\rho_0=1/(2D)$ and $V\ll D$, this becomes
\begin{align}
\frac{F}{NN_s}={}&-\frac{\rho_0D^2}{2}
+\rho_0V^2\left[\log\frac{V^2}{D^2}-1\right]
\nonumber\\
&+\frac{V^2}{J_K}+O(\rho_0V^4/D^2).
\end{align}
Stationarity then gives
\begin{equation}
\rho_0\log\frac{V^2}{D^2}+\frac1{J_K}=0,
\qquad V\simeq D\exp\left(-\frac1{2\rho_0J_K}\right).
\end{equation}
The associated coherence energy or Kondo temperature is of order $T_K = V^2/D$. The numerical prefactor in the expression for $V$ depends on details of the conduction density of states; the response results below are expressed directly in terms of $V$.

\section{Calculation of the Dielectric Constant}
\subsection{Dielectric response and optical conductivity}

We define the relative permittivity through the macroscopic internal electric field,
\begin{equation}
\mathbf P(\omega)=\chi_e(\omega)\mathbf E(\omega),
\qquad \mathbf D(\omega)=\varepsilon_0\varepsilon_r(\omega)\mathbf E(\omega),
\label{eq:Polarization}
\end{equation}
so that $\varepsilon_r=1+\chi_e/\varepsilon_0$\cite{Zangwill2012}. With the convention $\exp(-i\omega t)$, the polarization current is $\mathbf j=-i\omega\mathbf P$. Hence
\begin{equation}
\varepsilon_r(\omega)=1+\frac{i\sigma(\omega)}{\varepsilon_0\omega}.
\label{eq:dieleccond}
\end{equation}
We assume cubic or rotational symmetry, so that the local dielectric tensor reduces to a scalar. Isotropy does not follow from the $\mathbf q\to0$ limit alone. For the clean gapped state, the local electric response can be extracted from the transverse optical conductivity by taking $\mathbf q=0$ before $\omega\to0$. This avoids introducing the screened response to an external longitudinal potential.

A vanishing dc conductivity does not imply a vanishing dielectric response. Virtual transitions across the gap produce a reactive current linear in frequency,
\begin{equation}
\sigma(\omega)=-i\omega\varepsilon_0[\varepsilon_r(0)-1]+O(\omega^3).
\end{equation}
Equivalently, the Kramers--Kronig relation gives
\begin{equation}
\varepsilon_r(0)-1=\frac{2}{\pi\varepsilon_0}
\int_0^\infty d\omega\,\frac{\operatorname{Re}\sigma(\omega)}{\omega^2}.
\label{eq:KK-dielectric}
\end{equation}
Moving conduction-band optical weight to a small but finite excitation energy can therefore generate a large dielectric constant.

\subsection{Interband response of the hybridized insulator}

For local hybridization and dispersionless $f$ fermions, the spatial current vertex comes entirely from the conduction band. Define
\begin{equation}
\int_{\mathbf k}\equiv\int_{\rm BZ}\frac{d^3k}{(2\pi)^3},
\qquad v_{\mathbf k i}=\frac1\hbar\partial_{k_i}\epsilon_{\mathbf k}.
\end{equation}
The integral is per unit volume and carries no spin sum. We now evaluate the physical two-spin response of the mean-field bands. The uniform current vertex is $-e v_{\mathbf k i}$ on the conduction component, where $e>0$ is the elementary charge. The sign of the charge drops out of the current correlation function.
\begin{widetext}

Let $i\nu_r$ be a bosonic Matsubara energy and define the London Kernel
\begin{equation}\label{LondonK}
 Q_{ij}(i\nu_r)=2e^2T\sum_n\int_{\mathbf k}
 v_{\mathbf k i}v_{\mathbf k j}
\biggl[ G_c(i\omega_n,\mathbf k)G_c(i\omega_n+i\nu_r,\mathbf k)- (i\nu_r\rightarrow 0)\biggr],
\end{equation}
\end{widetext}
where $\omega_n=(2n+1)\pi T$ and $\nu_r = 2r  \pi  T$ (setting $k_B=1$) are Matsubara frequencies, while the factor of two accounts for the spin degeneracy. The second part of this expression is the diamagnetic term in the conductivity, whose subtraction enforces the absence of a response to a static vector potential.  Now since $j_i(i\nu_r) = - Q_{ij}A_j(i\nu_r)$, and $E_j(i\nu_r) \equiv -\partial_t A_j \equiv -\nu_r A_j(i\nu_r) $, 
the conductivity is consequently
\begin{equation}
\sigma_{ij}(i\nu_n)=\frac{Q(i\nu_r)}{\nu_r}.
\end{equation}

Splitting the Green's function into its two poles
\bea
G({\bf k},z) = \frac{w^+_{\bf k}}{z-E^+_{\bf k}}+ \frac{w^-_{\bf k}}{z-E^-_{\bf k}}
\eea
where $w^{\pm}_{\bf k} = \frac{1}{2}\bigl(1 \pm \frac{\epsilon_{\bk}}{\sqrt (\epsilon_{\bk}^2 + 4 V^2)}\bigr)$, converting the Matsubara sum at zero temperature into a contour integral ($ i\omega_n\rightarrow z$, $ T \sum_n \rightarrow\int_{-i \infty}^{i\infty} \frac{dz}{2 \pi i}$),  closing the contour around the two   poles in the negative half plane at $z= E^-_{\bk}$ and $z= E^-_{\bk}-i\nu_n$
gives
\begin{eqnarray}
Q(i\nu_r) &=& 4 e^2 \int_{\bf k}v_{\mathbf k i}v_{\mathbf k j} 
\frac{\nu_r^2 w^+_{\bf k}w^-_{\bf k}}{(E^+_{\bk}-E^-_{\bk})(\nu_r^2 + (E^+_{\bk}-E^-_{\bk})^2 )}\cr &&
\end{eqnarray}
Writing $s_{\mathbf k}=E^+_{\mathbf k}-E^-_{\mathbf k}=\sqrt{\epsilon_{\mathbf k}^2+4V^2}$, the conduction spectral weights of the lower and upper bands obey $w_-w_+=V^2/s_{\mathbf k}^2$. This then yields 
\begin{equation}
\sigma_{ij}(i\nu_r)=\frac{Q(i\nu_r)}{\nu_r}=4e^2V^2\nu_r\int_{\mathbf k}
\frac{v_{\mathbf k i}v_{\mathbf k j}}
{s_{\mathbf k}^3[s_{\mathbf k}^2+(\nu_r)^2]}.
\end{equation}
It follows that
\begin{equation}
\varepsilon_{r,ij}(0)-\delta_{ij}
=\frac{4e^2V^2}{\varepsilon_0}\int_{\mathbf k}
\frac{v_{\mathbf k i}v_{\mathbf k j}}{s_{\mathbf k}^5}.
\label{eq:dielectric-k-integral}
\end{equation}
This expression is positive on the diagonal and contains only interband processes. It describes the same intrinsic hybridization-induced polarization mechanism evaluated numerically  in Appendix A of Ref.~\cite{Skinner2019}. Here we obtain the response from the optical current correlator for a flat $f$ level and use it to derive the plasma-weight estimate below. 

\subsection{Plasma-weight estimate}

To evaluate Eq.~\eqref{eq:dielectric-k-integral}, introduce the transport density of states per spin,
\begin{equation}
\Phi_{ij}(\epsilon)=\int_{\mathbf k}v_{\mathbf k i}v_{\mathbf k j}
\delta(\epsilon-\epsilon_{\mathbf k}).
\end{equation}
For an isotropic band $\Phi_{ij}=\delta_{ij}\Phi$. If $\Phi$ varies slowly on the scale $V$ near the unhybridized Fermi surface, it can be replaced by $\Phi(0)$. The physical conduction-band plasma frequency is defined by
\begin{equation}
\varepsilon_0\omega_p^2=2e^2\Phi(0).
\label{eq:plasma-definition}
\end{equation}
For a parabolic band this is $\omega_p^2=n_ce^2/(\varepsilon_0m_c)$, with $n_c$ including both spins. The factor of two in Eq.~\eqref{eq:plasma-definition} must be retained because $\Phi$ is defined per spin.

For $V\ll D$, the rapidly converging energy integral may be extended to infinity:
\begin{align}
\varepsilon_r(0)-1
&\simeq 2(\omega_p)^2V^2
\int_{-\infty}^{\infty}\frac{d\epsilon}{(\epsilon^2+4V^2)^{5/2}}
\nonumber\\
&=\frac{1}{6}\left(\frac{\omega_p}{V}\right)^2 
\end{align}
where we have used the estimate $T_K = V^2/D$ for the Kondo temperature.
The extension of the limits and the replacement of $\Phi(\epsilon)$ by a constant are clearly crude approximations that give us the principle dependence of the dielectric constant on bulk properties; clearly, strong structure in the transport density of states requires using Eq.~\eqref{eq:dielectric-k-integral} directly. Nevertheless, we can draw the conclusion that the dielectric constant of a Kondo insulator is determined by the squared ratio of the 
plasma frequency to the direct optical gap $V$; this is a natural result
that reflects the zero-momentum character of the dielectric constant. This plasma-frequency/gap scaling has a historical precedent in the semiconductor dielectric model of Penn~\cite{Penn1962}; the present calculation gives its hybridization-specific coefficient. More generally, dielectric-gap bounds follow from the Kramers--Kronig relation and the optical sum rule~\cite{Onishi2024Gap}.
Notice that the square of the optical gap $V\approx \sqrt{T_K D}$ is also approximately determined by  the geometric mean bandwidth and the Kondo temperature, a feature observed in experiment\cite{dordevic}, thus the dielectric constant can also be written in the form
\begin{equation}
    \epsilon_r-1 = \frac{1}{6}\left(\frac{\omega_p}{V}\right)^2\approx \frac{1}{6}\left(\frac{\omega_p}{\sqrt{T_K D}}\right)^2 
    \label{eq:eps_tk_d}
\end{equation}

For illustration, $\omega_p=\unit[1]{eV}$ and $V=\unit[20]{meV}$ give $\varepsilon_r\simeq420$. This estimate demonstrates that a hybridization gap can generate a dielectric constant of several hundred, comparable in scale to that reported for \smb\cite{Dressel1999}.  Although a material-specific comparison requires the appropriate conduction-band optical weight and direct gap, together with contributions from other bands, lattice polarization, and any in-gap excitations, these additional contributions can be represented by a background permittivity over a frequency interval where they are approximately constant. The agreement in scale does not by itself exclude a contribution from lower-energy in-gap states. Bulk subgap ac conductivity has been reported in \smb~\cite{Laurita2016}, and its interpretation in terms of impurity states or a neutral Fermi surface remains a subject of discussion~\cite{Laurita2018}. Our estimate isolates the clean interband contribution associated with the hybridization gap.

\section{Calculation of the Magnetic Permeability}
\subsection{Static transverse response}

We next calculate the orbital magnetic response of the same mean-field insulator. This calculation does not include spin or Van Vleck contributions and therefore does not determine the full magnetic susceptibility of a material. We will follow the mixed convention, whereby $M = \chi (\mu_0 H)$. In this convention, 
the classic Pauli paramagnetic susceptibility of a Fermi sea is $\chi = \mu_B^2 \rho_v$, 
where $\rho_v$ is the density of states per volume,
while Landau diamagnetism gives rise to an additional orbital term $\chi_L = - \frac{1}{3} \mu_B^2 \rho_v$.
With this convention, the relative magnetic permeability is given by  $\mu_{r} = (1 + \mu_0 \chi)$.  

Let us choose a static transverse vector potential $\mathbf A=A_z\hat{\mathbf z}\exp(iqx)$ and define $j_z=-Q_{zz}(q)A_z$. Since $\mathbf j=\boldsymbol\nabla\times\mathbf M$ and, to linear order in the susceptibility, $\mathbf M=\chi_{\rm orb}\mathbf B$, we have
\begin{equation}
\chi_{\rm orb}=-\lim_{q\to0}\frac{Q_{zz}(q)}{q^2}.
\label{eq:chi-orb-definition}
\end{equation}
Here the static limit is taken first, unlike the optical limit used for the dielectric constant. A positive $Q_{zz}/q^2$ corresponds to diamagnetism.

For a separable conduction dispersion, including the isotropic parabolic band used below, the transverse vertex has no $q$ dependence in this geometry. Combining the paramagnetic bubble with the uniform diamagnetic subtraction gives
\begin{align}
Q_{zz}(q)={}&2e^2 T\sum_n\int_{\mathbf k}v_{\mathbf k z}^2
\Bigl[G_c(i\omega_n,\mathbf k-\mathbf q/2)
\nonumber\\
&\hspace{17mm}\times G_c(i\omega_n,\mathbf k+\mathbf q/2)
-G_c(i\omega_n,\mathbf k)^2\Bigr].
\end{align}
This expression is specialized to the stated dispersion and local hybridization; a general multiband model requires its full electromagnetic vertices.

Define $v_i=\partial_{i}\epsilon_{\mathbf k}$ and $\eta_{ij}=\partial_{i}\partial_{j}\epsilon_{\mathbf k}$. Because the self-energy $V^2/z$ is momentum independent,
\begin{equation}
\partial_{x}G_c=v_xG_c^2,
\qquad \partial_{x}^2G_c=\eta_{xx}G_c^2+2v_x^2G_c^3.
\end{equation}
Expanding the product of Green functions gives
\begin{align}
&G_c(\mathbf k-\mathbf q/2)G_c(\mathbf k+\mathbf q/2)-G_c^2\nonumber\\
&\qquad=\frac{q^2}{4}\left(\eta_{xx}G_c^3+v_x^2G_c^4\right)+O(q^4).
\end{align}
and thus
\bea
Q = \frac{1}{2}q^2 e^2 T\sum_n\int_{\mathbf k}v_{ z}^2\left(\eta_{xx} G_c^3 +  v_x^2 G_c^4\right).
\eea
For a separable dispersion, we can simplify the integral by a sequence of integration by parts in $k_x$ and $k_z$, with vanishing boundary terms. Making extensive use of the identity $\partial_i G = v_i G^2$, we obtain
\begin{eqnarray}
   \int_{\mathbf k}v_{ z}^2\biggl(\eta_{xx} G_c^3 &+&  v_x^2 G_c^4\biggr)=
  \int_{\mathbf k}v_{ z}^2\left(-v_x \partial_x(G_c^3) +  v_x^2 G_c^4\right)\cr
       &=&-2\int_{\mathbf k}v_{ z}^2v_{ x}^2G_c^4 = -\frac{2}{3}\int_{\mathbf k}v_{ z}^2v_{x}\partial_xG_c^3\cr
       &=& \frac{2}{3}\int_{\mathbf k}v_{ z}^2\eta_{xx}G_c^3 = \frac{1}{3}\int_{\mathbf k}\eta_{xx}v_{ z}\partial_z(G_c^2) \cr
        &=& -\frac{1}{3}\int_{\mathbf k}\eta_{xx}\eta_{ zz}G_c^2 
\end{eqnarray}
so that 
\begin{equation}
Q_{zz}(q)=-\frac{e^2q^2}{6}T\sum_n\int_{\mathbf k}
\eta_{xx}\eta_{zz}G_c(i\omega_n,\mathbf k)^2+O(q^4).
\end{equation}
The spin degeneracy is already included in this coefficient.

At zero temperature, with the lower band filled and the upper band empty,
we can calculate
\begin{eqnarray}  
T\sum_nG_c(i\omega_n,\mathbf k)^2 &=& \frac{\partial}{\partial \epsilon_{\bk}}
\int _{-i\infty}^{i\infty}\frac{dz}{2\pi i} G_c(z,\bk)\cr
&=& \frac{\partial}{\partial \epsilon_{\bk}}\int _{-i\infty}^{i\infty}\frac{dz}{2\pi i}  \left( 
\frac{w_{\bk}^+ }{z-E_{\bk}^+ }+\frac{w_{\bk}^- }{z-E_{\bk}^- } \right)\cr
&=& \frac{\partial w^-_{\bk}}{\partial \epsilon_{\bk}}.
\label{eq:g2}
\end{eqnarray}

Thus
\begin{align}
    \chi_{\rm orb}&=-\frac{e^2}{6\hbar^2}\int_{\mathbf k}
\eta_{xx}\eta_{zz} \left( -\frac{\partial w^-_{\bk}} {\partial \epsilon_{\bk}}\right)\label{eq:orbital-integrala}\\
&=-\frac{e^2V^2}{3\hbar^2}\int_{\mathbf k}
\frac{\eta_{xx}\eta_{zz}}{(\epsilon_{\mathbf k}^2+4V^2)^{3/2}},
\label{eq:orbital-integral}
\end{align}
where we have restored $\hbar$.

\subsection{Comparison with Landau diamagnetism}

For an isotropic parabolic conduction band, $\eta_{xx}=\eta_{zz}=\eta=\hbar^2/m_c$. Let $\rho_v(\epsilon)=2\int_{\mathbf k}\delta(\epsilon-\epsilon_{\mathbf k})$ denote the conduction electron
density of states per unit volume including both spins (distinct from the per-flavor, per-site $\rho_0$ used in the saddle-point equation). If $\rho_v$ is nearly constant over the hybridization scale, Eq.~\eqref{eq:orbital-integrala} gives
\begin{align}
\chi_{\rm orb}
&\simeq- \frac{e^2\rho_v(0)\eta^2}{\pv{12}\hbar^2}\overbrace{\int_{-\infty}^{\infty} \left(-\frac{\partial w^-_{\bk}} {\partial \epsilon_{\bk}}\right)d\epsilon}^{=1}\cr \cr
&=-\frac{e^2\rho_v(0)\eta^2}{12\hbar^2} .
\label{eq:enint}
\end{align}
Substituting  $\eta = \hbar^2/m_c $ , we discover that the
diamagnetic susceptibility is unrenormalized from the Landau value
\begin{equation}
\boxed{\chi_{\rm orb}\simeq\chi_L=-\frac{1}{3}\tilde\mu_{B}^2 \rho_v}
\end{equation}
where $\tilde \mu_{B} = e\hbar / (2 m_c)$ is the Bohr magneton for a conduction electron mass $m_c$. 
For an isotropic crystal, we can qualitatively understand this result as a consequence of the non-conservation of the orbital angular momentum induced by the hybridization. From equation \eqref{eq:orbital-integrala}, we see there is  a smearing of spectral weight 
  from a delta-function at the Fermi surface $- \partial w_{\bk}^0/\partial \epsilon_{\bk}\sim \delta(\epsilon_{\bk})$  into a broadened function $- \partial w_{\bk}^0/\partial \epsilon_{\bk} = 2V^2/[\epsilon_{\bk}^2 + 4V^2]^{3/2}$, of width $\sim 2V$ around the Fermi surface.  

The equality with the Landau value assumes constant band curvature, a slowly varying density of states, and integration limits far from the hybridization scale. It is not an exact identity for an arbitrary lattice band. For a smooth three-dimensional parabolic-band density of states with the Fermi energy and band-edge distances of order $D$, the leading relative corrections are of order $(V/D)^2\log(D/V)$, together with nonlogarithmic terms of order $(V/D)^2$. The zero-temperature insulating limit is taken before $V\to0$; at any finite temperature, thermal carriers become relevant once the temperature becomes comparable with the indirect gap.

Within these assumptions, coherent hybridization therefore produces a large dielectric constant without a corresponding enhancement of orbital permeability. The ordinary orbital contribution remains small, so the dominant change in the electromagnetic propagation speed, $c_0/\sqrt{\varepsilon_r\mu_r}$, comes from the electric response. This statement concerns the orbital part of $\mu_r$; assessing the total magnetic response requires the spin and other interband magnetic contributions as well.

One prediction of this simple model is that Kondo insulators without spin-orbit coupling should become diamagnetic at low temperatures: the opening of a spectral gap suppresses the Pauli susceptibility while preserving the orbital diamagnetic component, allowing the total susceptibility to change sign. This is something we might expect in transition metal Kondo insulators such as FeSi and FeSb$_2$.    Remarkably, the paramagnetic susceptibility of FeSb$_2$\cite{Diakhate2011} does indeed collapse at low temperatures, to reveal a residual diamagnetic component at low temperatures.
In FeSi, the paramagnetic susceptibility also collapses at low temperatures, but in this case, there is a small Curie low temperature upturn, possibly associated with spin impurities or defects which might hide the diamagnetic term we would expect\cite{jaccarino,Schlesinger1997}. 
In rare earth Kondo insulators, the large Van Vleck susceptibility associated with spin-orbit dominates at low temperatures, and whilst the total susceptibility reduces, there is no diamagnetism. 

\subsection{Internal gauge field and Higgs locking}
\label{sec:gauge-locking}

Before extending the calculation to momentum-dependent hybridization and a dispersive $f$ band, we discuss the internal gauge field associated with the Abrikosov-fermion constraint. The conduction electrons couple to the electromagnetic vector potential $\mathbf A$, whereas exchange-generated spinon hopping couples to an internal vector potential $\boldsymbol{\mathcal A}$. We absorb the electromagnetic coupling into $\mathbf a=e\mathbf A/\hbar$, so that both potentials have units of inverse length. Here the sign of $e$ is chosen consistently with minimal substitution $\mathbf k\to\mathbf k-\mathbf a$. Writing $V=|V|e^{i\theta}$, the transformations $c\to e^{i\alpha}c$ and $f\to e^{i\beta}f$ imply $\theta\to\theta+\beta-\alpha$. Consequently, the spatial Higgs term has the gauge-invariant form
\begin{equation}
 S_H=\frac{\rho_H}{2}\int d\tau\,d^3x\,
 \left|\boldsymbol\nabla\theta+\mathbf a-\boldsymbol{\mathcal A}\right|^2.
 \label{eq:higgs-locking}
\end{equation}
There is an analogous temporal term involving the hybridization phase, the electromagnetic scalar potential and the constraint field. In unitary gauge, $\theta=0$, Eq.~\eqref{eq:higgs-locking} gives a mass to the relative vector potential, locking $\boldsymbol{\mathcal A}$ to $\mathbf a$ at long wavelengths~\cite{Coleman2015,Coleman05m}. The common gauge field remains massless: this Higgs effect does not imply an electromagnetic Meissner effect or superconductivity.

The response is therefore initially a matrix in gauge-field space, in addition to its spatial indices. For a transverse polarization, suppressing these indices and writing $p=(\mathbf q,i\nu_r)$, the quadratic action is
\begin{widetext}
    \begin{equation}
 S^{(2)}=\frac12\sum_p
 \begin{pmatrix}a_{-p}&\mathcal A_{-p}\end{pmatrix}
 \mathbb K(p)
 \begin{pmatrix}a_p\\\mathcal A_p\end{pmatrix},
\end{equation}
\begin{equation}
 \mathbb K=
 \begin{pmatrix}\Pi_{cc}&\Pi_{cf}\\\Pi_{fc}&\Pi_{ff}\end{pmatrix}
 +\rho_H\begin{pmatrix}1&-1\\-1&1\end{pmatrix}.
 \label{eq:gauge-london-matrix}
\end{equation}
Here $\Pi$ is the residual kernel after separating the relative-field mass from the same effective action; the Higgs contribution is not counted a second time. In the calculations we have carried out, without an RKKY term, the f-current vertex vanishes, so that $\Pi_{cf}=\Pi_{ff} = 0$. More generally, the full kernel includes paramagnetic and diamagnetic terms, together with any independently specified internal gauge-field action. Integrating over the internal vector potential gives
\begin{align}
 K_{\rm em}=\left(
 \frac{e}{\hbar}\right)^2
 \left(
 \Pi_{cc}+\rho_H-(\Pi_{cf}-\rho_H)\frac{1}{(\Pi_{ff}+\rho_H)}
 (\Pi_{fc}-\rho_H)\right).
 \label{eq:gauge-schur}
\end{align}
 In the low momentum, low frequency locked limit, Eq.~\eqref{eq:gauge-schur} reduces to
\begin{equation}
 K_{\rm em}=\Pi_{cc}+\Pi_{cf}+\Pi_{fc}+\Pi_{ff}+\cdots.
 \label{eq:gauge-locked-kernel}
\end{equation}
\end{widetext}

For an analytic, even transverse response in a gapped, time-reversal-invariant insulator, the leading momentum and frequency dependence of the $\rho_{H}$ are of order $\nu_r^2$ and $q^2$. Corrections due to finite relative-field stiffness then enter at fourth derivative order, provided $\rho_H$ remains nonzero. An independent internal Maxwell term, if present, contributes already at second derivative order and must be retained. The insulating derivative expansion is taken at a nonzero gap, before approaching a band closing.

In the original local-hybridization Kondo model, without intermoment exchange, the $f$ fermions have no spatial hopping and there is no independent spatial spinon link field. No nonzero spatial stiffness in Eq.~\eqref{eq:higgs-locking} need be assumed for that calculation: its transverse current vertex comes entirely from the conduction dispersion. Once exchange generates spinon hopping, the matrix formulation supplies the appropriate extension. In the mixed-valence formulation below, the $f$ hopping instead originates from a charged physical Anderson orbital, represented by the gauge-invariant combination $\bar V f$. Its electromagnetic coupling follows directly by attaching Peierls phases to the hopping amplitudes. This differs microscopically from neutral exchange-generated spinon hopping, but leads to the same coherent quasiparticle prescription in the locked regime.

With consistent bond phases for all nonlocal terms, the common vector potential minimally gauges the full saddle Hamiltonian,
\begin{equation}
 {\cal H}(\mathbf k)\longrightarrow {\cal H}(\mathbf k-\mathbf a).
 \label{eq:locked-minimal-coupling}
\end{equation}
Thus derivatives of both diagonal dispersions and of the momentum-dependent hybridization enter the current vertex; second derivatives supply the corresponding diamagnetic vertices. The following calculations use this locked, fixed-saddle quasiparticle response. Dynamical amplitude and additional constraint or bond-field corrections are not included.

\section{Topological Kondo Insulator}
\label{sec:tki}

We now generalize the above treatment to topological Kondo insulators. 
Here, one of the interesting questions concerns the behavior in the vicinity of the quantum phase transition between a conventional and topological insulator. At the transition, the bulk gap closes, forming a three-dimensional Dirac point. The logarithmic orbital diamagnetic singularity of three-dimensional Dirac electrons is already known~\cite{Koshino2016}. We recover this behavior in the present quasiparticle model and examine it together with the dielectric response on approaching the band inversion from the insulating phases.

In an insulator, the lower band is filled, which implies that the sum of the f-electron and conduction electron density per spin is fixed. In a simple two band Kondo lattice of the form considered here, this implies that  
\begin{equation}
n_f+n_c=1.
\label{eq:KL-filling}
\end{equation}
where $n_f$ is the number of f-electrons per spin per unit cell. 
Tuning through a topological quantum critical point requires a {\sl continuous} redistribution of fermions from the conduction to f-electrons. However, in a strict Kondo lattice, $n_f=Q/N=q$ is a fixed rational number that can not be continuously varied.  One way to avoid this, is to take advantage of the large $N$ limit where $q=n_f/N$ can be tuned continuously.
We prefer to take a more physical route,  switching the calculation to a mixed-valent Anderson model.  We can formulate the infinite $U$ Anderson lattice using a slave boson formulation of the model, where the constraint becomes  $Q = n_f + b\dg b$, and in which case the insulating condition becomes 
\bea
n_c + (q  - |\tilde b|^2)= 1 
\eea
where $\tilde b=  b/\sqrt{N}$. Thus  
by tuning up the degree of mixed valence, we convert f-electrons into  conduction electrons, inducing a topological phase transition\cite{Coleman2015}.

\subsection{Mixed valence formulation of the Kondo lattice }

A momentum-dependent, odd-parity hybridization provides a route to a topological Kondo insulator\cite{dzero2010}.   In order to preserve the $SU(2)$ spin algebra of the spin-orbit coupling, while also making a large $N$ limit, we formally employ an SP($N/2$) large $N$ expansion of the infinite $U$ Anderson model, where $N$ is even.  One can think about SP$(N/2)$ as an $N/2$-fold replication of the up and down spin components, so that now $\sigma \in (\pm 1,\dots \pm N/2)$\cite{flint_natphys2008} divides up into $N/2$ time-reversed pairs.  Since $SU(2)=SP(1)$, for $N=2$ the SP($N/2$) approach reverts to an SU$(2)$ topological Kondo insulator

There is an economic way to convert the Lagrangian of the Kondo lattice to a mixed valent Kondo lattice\cite{Coleman2015}. Let $V_0/\sqrt{N}$ be the bare hybridization scale of the underlying infinite $U$ Anderson model and let $V$ denote the renormalized hybridization common to both the Kondo and Anderson model.
In the large-$N$ normalization, $\tilde b=V/V_0$, then the  conversion of the action to a mixed valence model is implemented via the replacement\cite{Coleman2015}
\begin{equation}
\frac{\bar V V}{J_K}\longrightarrow\frac{\bar V V} {J_K}+\frac{\bar V(\lambda+ \partial_{\tau})V}{V_0^2},
\label{eq:mixed-replacement}
\end{equation}
where the time-derivative $\partial_{\tau}$ takes care of the dynamics of valence fluctuations, while the term proportional to $\lambda$ allows for the modified constraint $Q = n_f + N_f |V|^2/V_0^2$.  The modified action then becomes
\begin{widetext}
    \begin{align}
S&=\int_0^\beta d\tau\,\Biggl\{
\sum_{\mathbf k\alpha}\bar c_{\mathbf k\alpha}(\partial_\tau+\epsilon_{\mathbf k})c_{\mathbf k\alpha}
+\sum_{i\alpha}\bar f_{i\alpha}(\partial_\tau+\lambda_i)f_{i\alpha}
+\sum_{ij\alpha\beta}(\bar V_j\bar c_{i\alpha}\Phi({\bf R}_{ij})_{\alpha\beta}f_{j\beta}+{\rm H.c})+ H_f+\cr
&
N\sum_i\left(\frac{|V_i|^2}{J_K}+\frac{\bar V_i(\lambda+ \partial_{\tau})V_i}{V_0^2} -\lambda_iq\right)\Biggr\}.
\label{eq:MVact}
\end{align}
\end{widetext}
Here the hybridization  form factors are $\Phi({\bf R}) = (i/2) {\bf R}_{ij}\cdot \bm{\sigma}$ for nearest neigbor sites only.  In practice, we also need to include a small f-dispersion, added via the term
\bea\label{fdisp}
H_f=\sum_{ij,\alpha} \bigl(z_{ij}t_f({\bf R}_{ij})f\dg_{i\alpha}f_{j\sigma}+ {\rm H.c}\bigr)
\eea
which contains the Gutzwiller renormalization  $z_{ij}={\bar V_j V_i}/{V_0^2}$. For a bare local level $E_f<0$, this convention corresponds to $J_K=V_0^2/|E_f|$.

The mean-field theory assumes a constant $V_i=V$ and $\lambda_i=\lambda$ with Hamiltonian 
\bea
\hat H &=& \sum_{\bk \alpha,\beta}\psi \dg _{\bk\alpha}
{\cal H}(\bk)_{\alpha\beta}\psi_{\bk \beta}\cr
&+& N {\cal N}_s \left(\frac{V^2}{J_K} + \lambda \biggl[\frac{V^2}{V_0^2} -q\biggr]\right)
\eea
where $\psi_{\bk\alpha } = (c_{\bk\alpha}, f_{\bk \alpha})^T$ is a two component spinor ($\alpha \in (\sigma,-\sigma)$, ($\sigma \in (1, N/2)$), ${\cal N}_s$ is the number of sites and
\bea
{\cal H}(\bk) = \pmat{
\epsilon_{\mathbf k}
& 
V \phi_{\bk}\cdot \bm{\sigma}
\cr
V \phi_{\bk}\cdot \bm{\sigma}  
&
\epsilon_f (\bk)}
.
\eea

We can write the Hamiltonian in the compact form 
\begin{equation}
{\cal H}(\bk) =d_0(\mathbf k)\mathbb1+\mathbf d(\mathbf k)\cdot\boldsymbol\Gamma,
\qquad \mathbf d=(V\boldsymbol\phi_{\mathbf k},M_{\mathbf k}),
\label{eq:tki-hamiltonian}
\end{equation}
where the  
matrices are $\Gamma_i = \tau_1 \otimes \sigma_i$
for i = 1, 2, 3 and
$\Gamma_4 = \tau_3 \otimes \mathbb1$ and
$\boldsymbol\phi_{\mathbf k} = (\sin k_x , \sin k_y, \sin k_z)$ is the form factor of the hybridization, with unit lattice spacing, while 
\begin{eqnarray} d_0&=&\frac{\epsilon_{\mathbf k}+\epsilon_f(\mathbf k)}2,\cr
    M_{\mathbf k}&=&\frac{\epsilon_{\mathbf k}-\epsilon_f(\mathbf k)}2,
\end{eqnarray}
and 
\begin{align}
\epsilon_f(\mathbf k)=\lambda+z\xi_f(\mathbf k),\quad 
 z=\frac{V^2}{V_0^2}.
\end{align}
Here $\xi_{f\bk}= \sum_{\bf R}t_f({\bf R})e^{- i {\bf k}\cdot {\bf R}}$ is the bare $f$-electron  dispersion, renormalized by the Gutzwiller factor $z$ derived from the Gutzwiller projection of the f-band in \eqref{fdisp}.  
Up to an additive constant, the free energy per site per flavor is
then
\begin{equation}
\mathcal F=\mathcal F_{\rm bands}
+\frac{V^2}{J_K}+\lambda\left(\frac{V^2}{V_0^2}-q\right),
\qquad q=\frac QN.
\label{eq:mixed-free-energy}
\end{equation}

The upper and lower bands $E_\pm({\bf k})=d_0({\bf k})\pm E_{\bf k}$ are doubly degenerate, with
\begin{equation}
E_{\bf k}=\sqrt{M_{\mathbf k}^2+V^2|\boldsymbol\phi_{\mathbf k}|^2}.
\end{equation}
For a filled lower doublet and an empty upper doublet, stationarity of Eq.~\eqref{eq:mixed-free-energy} with respect to $\lambda$ gives
\begin{equation}
\boxed{q_f+z=q,\qquad q_f=\langle w_{f\bk}\rangle_{\bf k}}
\label{eq:mixed-constraint}
\end{equation}
where \begin{equation}
    w_{f\bk}^-=\frac{\partial E_-(\bk)}{\partial \lambda } = \frac12\left(1+\frac{M_{\mathbf k}}{E_{\bk}}\right),
\end{equation}
and $\langle a_{\bk}\rangle_{\bf k} \equiv N_s^{-1}\sum_{\bk}a_{\bk}$ denotes the average of $a_{\bk} $ over momentum space. 
Thus $q=1/2$ no longer fixes $q_f$ to $1/2$: a coherent mixed-valence saddle has $q_f=1/2-Z$. For $V\ne0$, stationarity with respect to $V$ gives
\begin{equation}
\frac1{J_K}+\frac{\lambda}{V_0^2}
=\frac12\left\langle\frac{|\boldsymbol\phi_{\mathbf k}|^2}{E}\right\rangle_{\mathbf k}
-\frac{\langle\xi_f w_f^-\rangle_{\mathbf k}}{V_0^2}.
\label{eq:mixed-amplitude}
\end{equation}
The last term accounts for the $V$ dependence of the f-dispersion $Z\xi_f$. It vanishes for a flat $f$ band. These equations must be solved together with the total filling condition, $-\partial\mathcal F/\partial\mu=n_{\rm tot}/N$. The filled-band formulas apply only where a common chemical potential lies between the maximum of the lower band and the minimum of the upper band.


The full Brillouin zone is essential for this self-consistency problem. A continuum mass $M= Bk^2$ with $B>0$ at criticality has $w_f^->1/2$ away from the node and cannot alone realize the constraint equation Eq.~\eqref{eq:mixed-constraint} at $q=1/2$. Compensating orbital weight must come from other momenta in a lattice model. A small $f$ dispersion is also necessary to maintain an indirect insulating gap. With an exactly flat $f$ level and odd hybridization vanishing at the time-reversal-invariant momenta, opposite signs of $M$ at different such momenta place states from both bands at the same $f$-level energy. Establishing a stable, globally insulating tuning trajectory therefore requires more than the local Dirac expansion.

\subsection{Matrix current and dielectric response}

Below the gauge-locking scale discussed in Sec.~\ref{sec:gauge-locking}, consistent electromagnetic minimal coupling of the charged Anderson orbitals gives the full quasiparticle velocity matrix (using the convention $\hbar=1$ for the momentum derivatives below)
\begin{equation}
 v_i=\partial_i{\cal H}=(\partial_i d_0)\mathbb1
 + (\partial_i \bm{d})\cdot \bm{\Gamma}.
\label{eq:tki-velocity}
\end{equation}

\begin{widetext}
The scalar bubble of Sec. II \eqref{LondonK}   is replaced by
\begin{equation}
Q_{ij}(i\nu_r)=e^2 T\sum_n\int_{\mathbf k}
\Tr[v_iG(i\omega_n+i\nu_r)v_jG(i\omega_n)-(i\nu_r\rightarrow 0)],
\end{equation}
with $G(z)=(z-H_{\mathbf k})^{-1}$, where the trace runs over  orbital and spin indices, absorbing the spin factor.

Replacing $T\sum_n\rightarrow \int_{-i\infty}^{i\infty} \frac{dz}{2\pi i}$ at zero temperature, and completing the contour over the negative half plane, we obtain
\bea
Q_{ij} &=& e^2\sum_{\bk} \left(
\left[
\frac{
{\rm Tr}[P_+v_iP_-v_j]
}{
i\nu_r-2E_{\bk}
} 
-\frac{{\rm Tr}[P_-v_iP_+v_j]
}{
i\nu_r+2E_{\bk}
}
+ \{i \nu_r\rightarrow 0\}
\right]
\right)\cr
&=& e^2\sum_{\bk} \left(\frac{\nu_r^2}{E_{\bk}(\nu_r^2+4E_{\bk}^2)}\right){\rm Tr}[P_-v_iP_+v_j]
\eea
where 
$P_\pm=(\mathbb1\pm\hat{\mathbf d}\cdot\boldsymbol\gamma)/2$. Here where we have used the symmetry of $Q_{ij}$ to interchange $P_-$ and $P_+$ in the second term of the first line, allowing us to combine the two terms into one.  
\end{widetext}

Using $\epsilon_{ij} = \delta_{ij} + \frac{1}{\epsilon_0 \nu_r^2}Q_{ij}$,
the  static dielectric contribution is then
\begin{equation}
\delta\varepsilon_{ij}
=\frac{e^2}{\varepsilon_0}\int_{\mathbf k}
\frac{\Tr[P_-v_iP_+v_j]}{4E_{\bk}^3},
\label{eq:tki-interband}
\end{equation}
where  $\varepsilon_{r,ij}=\varepsilon^{\rm bg}_{ij}+\delta\varepsilon_{ij}$. The background derives from high-energy virtual charge fluctuations omitted from the model.

Carrying out the projection of the velocity operators (see Appendix \ref{AppA})
\bea
{\rm Tr}[P_-v_iP_+v_j]= 2 ( \partial_i\bm{d}\cdot \partial_j\bm{d} - \partial_i E_{\bk}\partial_j E_{\bk}),
\eea
so Eq.~\eqref{eq:tki-interband} reduces to
\begin{equation}
{\delta\varepsilon_{ij}
=\frac{e^2}{2\varepsilon_0}\int_{\mathbf k}
\frac{\partial_i\mathbf d\cdot\partial_j\mathbf d
-(\partial_iE)(\partial_jE)}{E_{\bk}^3}.}
\label{eq:tki-dielectric-trace}
\end{equation}
Notice that if we denote the unit vector $\mathbf{n}(\bk)=\mathbf{d}(\bk)/E_{\bk}$, then we can rewrite the
dielectric constant in a  compact form
\begin{equation}
\boxed{\delta\varepsilon_{ij}
=\frac{e^2}{2\varepsilon_0}\int_{\mathbf k}
\frac{1}{E_{\bk}}(\partial_i{\mathbf  n}\cdot\partial_j{\mathbf  n}).}
\label{eq:tki-dielectric-traceq}
\end{equation}
The quantity 
\begin{equation}\label{qmetric}
g_{ij}(\bk) = \frac{1}{2}\partial_i\mathbf n\cdot\partial_j\mathbf n=\operatorname{Re}\sum_{a=1}^{2}\langle\partial_i u^-_{\bk a}|(1-P^-_{\bk})|\partial_j u^-_{\bk a}\rangle
\end{equation}
is the quantum metric traced over the occupied Kramers doublet (see Appendix \ref{AppBx}), and the formula
\begin{equation}
\delta\varepsilon_{ij}
=\frac{e^2}{\varepsilon_0}\int_{\mathbf k}
\frac{g_{ij}(\bk)}{E_{\bk}}.
\label{eq:tki-dielectric-tracez}
\end{equation}
recovers  the quantum-metric expression for the  dielectric response for the polarizability an non-interacting insulator~\cite{Komissarov2024,Onishi2025}.   
The electronic dielectric susceptibility is thus an inverse-excitation-energy-weighted momentum-space integral of the quantum metric.


\subsection{Continuum dielectric response at a topological band inversion}

In the vicinity of an  band-inversion point, we can simplify the dispersion, taking
\begin{eqnarray}
\mathbf d&=&(ak_x,ak_y,ak_z,\delta+Bk^2), \cr
E^2&=&|\mathbf{d}|^{2}=a^2k^2+(\delta+Bk^2)^2,
    \end{eqnarray}
where  $a=V/k_F>0$ and $k_{F}$ is a reference momentum used to
normalize the hybridization. For local dispersions $\epsilon_{\mathbf k}=c_0+\alpha_ck^2$ and $\epsilon_f=f_0+\alpha_fk^2$, the mass and relative curvature are $\delta=(c_0-f_0)/2$ and $B=(\alpha_c-\alpha_f)/2$. 
Substituting these quantities into \eqref{eq:tki-dielectric-trace}, carrying out the angular average and simplifying the integrand (see Appendix\ \ref{App2}), we obtain
\begin{equation}
\delta\varepsilon
=\frac{e^2a^2}{12\pi^2\varepsilon_0}
\int_0^\Lambda dk\,k^2
\left[\frac{2}{E^3}+\frac{(\delta-Bk^2)^2}{E^5}\right].
\label{eq:tki-radial}
\end{equation}
To gain more insight into this relation,
we need to identify the key energy scales of the insulator.  If we identify  $Bk^2=\hbar^2k^2 /(2m_{eff})$ as the non spin-orbit component of the valence-conduction band (where $\frac{1}{m_{eff}} = \frac{1}{2}\left(\frac{1}{m_c}+ \frac{1}{m_f}\right)$ is the effective mass of the two bands), then we can identify 
\begin{equation}
B k_F^2 = E_F
\end{equation}
as an effective Fermi energy scale. This permits us to introduce a Kondo 
temperature 
\begin{equation}
T_K\equiv\frac{V^{2}}{ E_F}=\frac{V^{2}}{ Bk_{F}^{2}}=\frac{a^2}{B} 
\label{eq:tki-coherence-scale}
\end{equation}
and tuning parameter
\begin{equation}\label{}
r=\frac{\delta}{T_K}=\frac{Bk_{F}^{2}}{V^2}\delta .
\end{equation}
When $E_F$ is of order the conduction half-bandwidth $D$, $T_K$ is of the same order as $T_K\sim V^2/D$.  

\begin{figure*}[t]
\includegraphics[width=0.98\textwidth]{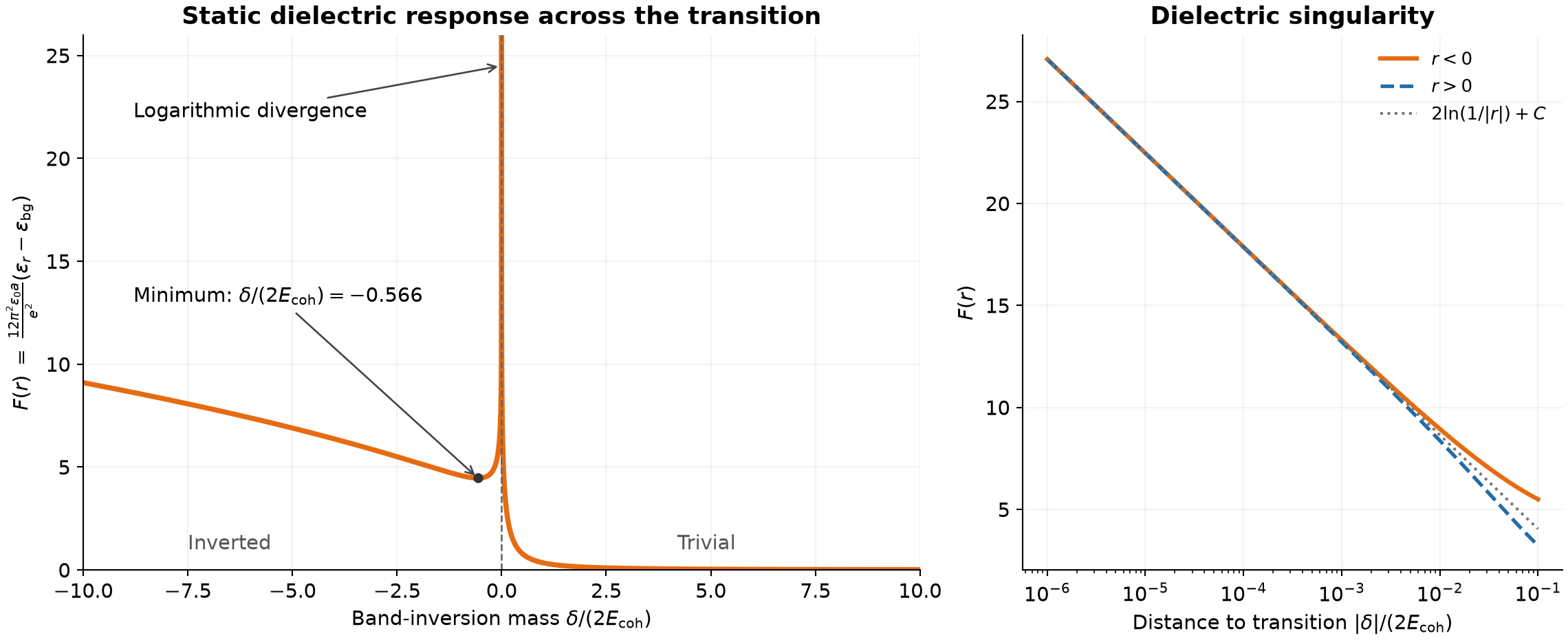}
\caption{Calculated static electronic dielectric response of the continuum model at fixed $a$ and $B$, plotted against the band-inversion mass in units of $2E_{\rm coh}=a^2/B$. In the flat-$f$ parabolic limit, $E_{\rm coh}=V^2/E_F$, of order the Kondo coherence energy. Left: the dimensionless function $F(r)$ has an inverted-side minimum and a logarithmic divergence at the gap closing, clipped by the plot boundary. Right: the two sides approach the same leading singularity $2\ln(1/|r|)+C$; $C$ is an additive constant chosen to match the small-positive-$r$ curve. The lower doublet is assumed filled and the upper doublet empty. This curve is not a self-consistent mixed-valence tuning trajectory or a fit to a material.}
\label{fig:dielecTKI}
\end{figure*}

To simplify our result, we rescale $x=Bk/a$, so that $\delta - Bk^2 = (r-x^2) T_K$ and 
$E^2 = T_K^2(x^2 + (r+x^2)^2)$. With this change of variables, 
\begin{equation}\label{eq:tki-scaling}
    \delta\varepsilon=\frac{e^2}{12\pi^2\varepsilon_0a}F(r)
\end{equation}
where 
\begin{align}
F(r)&=\int_0^\infty dx\,x^2
\left[\frac{2}{R^3}+\frac{(r-x^2)^2}{R^5}\right],\\
R^2&=x^2+(r+x^2)^2.
\end{align}
Here, we have taken the liberty of extending the integration limit to infinity. 
Figure \ref{fig:dielecTKI} shows the dielectric constant as a function of the tuning parameter $r=\delta/(2k_BT_K)$. For simplicity, the mean-field parameters have been fixed while $r$ was varied. 
 It dielectric function displays a 
a logarithmic singularity at $r=0$. 

At criticality the small-$x$ integrand is $2/x+O(x)$. Consequently,
\begin{equation}
\delta\varepsilon_{\rm sing}
=\frac{e^2}{6\pi^2\varepsilon_0a}
\log\frac{E_{\rm UV}}{|\delta|},
\label{eq:tki-log}
\end{equation}
up to nonsingular terms. The upper scale is of order $a^2/B$ if the continuum model remains valid to that energy; otherwise it is set by the lattice crossover. The divergence is the limit approached from a gapped state. At the gap closing itself the static insulating permittivity is not finite. A finite-frequency or finite-temperature comparison requires the corresponding dynamical response and, where present, intraband carriers.

The crossover from the conventional hybridization response to the critical logarithm of the topological phase transition can be made explicit by factoring out the  dielectric scale of a normal Kondo insulator.  Suppose, we on the  the inverted side, $\delta<0$,  we define a  unhybridized crossing momentum $k_0=\sqrt{-\delta/B}$ and hybridization at this momentum, $V(k_0)=ak_0$. In the flat-$f$, parabolic-conduction limit, $B=\hbar^2/(4m_c)$, let $\omega_p^2(k_0)=e^2k_0^3/(3\pi^2\varepsilon_0m_c)$ denote the plasma weight of the unhybridized conduction sea. Equation~\eqref{eq:tki-scaling} then takes the crossover form
\begin{equation}
\boxed{\delta\varepsilon
=\frac{[\hbar\omega_p(k_0)]^2}{6V(k_0)^2}
\,\mathcal G\!\left(\frac{\delta}{T_K}\right),
\qquad \delta<0,}
\label{eq:tki-dielectric-crossover}
\end{equation}
where
\begin{equation}
\mathcal G(r)=\frac{3F(r)}{8\sqrt{-r}},\qquad
\mathcal G(r)\sim
\begin{cases}
1, & r\to-\infty,\\[2pt]
\displaystyle\frac{3}{4\sqrt{-r}}\ln\frac1{|r|},
& r\to0^-.
\end{cases}
\end{equation}
Thus far inside the inverted regime we recover the conventional response but as the crossing sphere shrinks toward the inversion point, the conventional prefactor scales as $\sqrt{-r}$, which cancels the inverse square root in $\mathcal G(r)$, leaving the logarithmic response in Eq.~\eqref{eq:tki-log}. The crossover is controlled by $|\delta|\sim T_K=a^2/B$, rather than by the hybridization amplitude $V$ alone. The original function $F(r)$ in Eq.~\eqref{eq:tki-scaling} describes both sides of the inversion; the plasma-weight normalization above applies on the inverted side, where the unhybridized crossing sphere exists.

Along a mixed-valence trajectory, $a$, $B$, and $\delta$ must  be obtained from Eqs.~\eqref{eq:mixed-constraint} and \eqref{eq:mixed-amplitude} for specified lattice bands and filling. If $\delta$ passes through zero while $a$ remains finite and the insulating gap closes only at the inversion point, the logarithm in Eq.~\eqref{eq:tki-log} survives. A simultaneous collapse of $V$ requires a detailed low-energy analysis. 

\subsection{Orbital magnetic response}
\label{sec:tki-orbital}

The matrix current also permits an explicit calculation of the orbital susceptibility. We work at zero temperature with a filled lower doublet, an empty upper doublet, and fixed uniform saddle fields. The magnetic field enters through the common-field minimal coupling of Sec.~\ref{sec:gauge-locking}, including its diamagnetic vertices; no additional spin Zeeman term is included. We retain the average curvature as well as the relative curvature,
\begin{align}
H_{\mathbf k}&=(d_{00}+Ck^2)\mathbb1
+a\mathbf k\cdot\boldsymbol\gamma+(\delta+Bk^2)\gamma_4,\\
C&=\frac{\alpha_c+\alpha_f}{2},\qquad
B=\frac{\alpha_c-\alpha_f}{2}>0.
\end{align}
The constant $d_{00}$ includes the chemical-potential reference. Unlike the electric interband matrix elements, the orbital response depends on $C$. The velocity vertices are
\begin{equation}
\hbar v_i=\nabla_i H_{\mathbf k}=2Ck_i\mathbb1+a\gamma_i+2Bk_i\gamma_4.
\label{eq:tki-orbital-velocity}
\end{equation}

Choosing $\mathbf q=q\hat{\mathbf x}$ and $\mathbf A=A_z\hat{\mathbf z}$, so that the magnetic field is along $y$, the static transverse response is then
\begin{equation}
Q_{zz}(q)=-e^2k_BT\sum_n\int_{\mathbf k}
\Tr[v_zG_-v_zG_+-v_zGv_zG],
\end{equation}
where we denote $G_\pm=G(i\omega_n,\mathbf k\pm\mathbf q/2)$.
The trace includes the spin degeneracy, and the subtraction incorporates the uniform diamagnetic cancellation. In this model $\nabla_{k_x}v_z=0$. Expanding in $q$, integrating by parts, and using $\nabla_{x}G= Gv_xG$ gives
\begin{equation}
\chi_{{\rm orb},y}=\frac{\mu_0e^2}{2}k_BT\sum_n\int_{\mathbf k}
\Tr[v_zGv_xGv_zGv_xG].
\label{eq:tki-orbital-trace}
\end{equation}
This is a Fukuyama-type Green-function expression for the orbital response~\cite{Fukuyama1971}, specialized here to the stated continuum Hamiltonian.

To evaluate the trace, we set $w=z-d_0$ and use
\begin{equation}
G(z,\mathbf k)=\frac{w\mathbb1+\mathbf d\cdot\boldsymbol\gamma}{w^2-E^2}.
\end{equation}
The numerator of the four-Green-function trace is a polynomial of degree four in $w$. With only the lower pole occupied, its zero-temperature frequency sums are residues at $w=-E$. The non-vanishing contour integrals  appearing in the trace are
\begin{equation}
    \oint \frac{dz}{2\pi i}\left[\frac{w^n}{(w^2-E^2)^4}\right] = \begin{dcases}
        \frac5{32E^7}, &(n=0)\\
        -\frac1{32E^5},&(n=2)\\
        \frac1{32E^3}, &(n=4)
    \end{dcases}
\end{equation}
Taking the matrix trace, averaging over momentum directions, and reducing the radial expression by integration by parts gives
\begin{equation}
{\begin{aligned}
\chi_{\rm orb}&=\frac{\mu_0e^2a^2}{6\pi^2\hbar^2}
\int_0^\infty dk\,\frac{k^2}{E^3}\\
&\quad\times[2B\delta-a^2+4(C^2-B^2)k^2].
\end{aligned}}
\label{eq:tki-orbital-radial}
\end{equation}
The integral converges at large momentum and is finite for $\delta\ne0$. 

Using the same tuning parameter used for the dielectric calculation, we define 
\begin{equation}
r=\frac{\delta}{2E_{\rm coh}}=\frac{B\delta}{a^2},\qquad
\eta=\frac CB,\qquad
\chi_D=\frac{\mu_0e^2a}{6\pi^2\hbar^2}.
\end{equation}
Equation~\eqref{eq:tki-orbital-radial} becomes
\begin{align}
\frac{\chi_{\rm orb}}{\chi_D}&=\mathcal X(r,\eta),\\
\mathcal X(r,\eta)&=\int_0^\infty dx\,
\frac{x^2[2r-1+4(\eta^2-1)x^2]}{[x^2+(r+x^2)^2]^{3/2}}.
\label{eq:tki-orbital-scaling}
\end{align}
In the  flat-$f$ band limit, $C=B$ and $\eta=C/B=1$, the diamagnetic susceptibility becomes: 
\begin{equation}
\boxed{\begin{aligned}
\mathcal X(r,1)&=(2r-1)\mathcal I(r),\\
\mathcal I(r)&=\int_0^\infty\frac{x^2\,dx}{[x^2+(r+x^2)^2]^{3/2}}.
\end{aligned}}
\label{eq:tki-orbital-flat}
\end{equation}
Thus the response is diamagnetic for $r<1/2$, but becomes paramagnetic for $r>1/2$, with a cross-over between the two at $\delta=E_{\rm coh}$, on the trivial side of the  topological phase transition transition. The positive paramagnetic response derives from   interband orbital processes.

\begin{figure*}[t]
\includegraphics[width=0.98\textwidth]{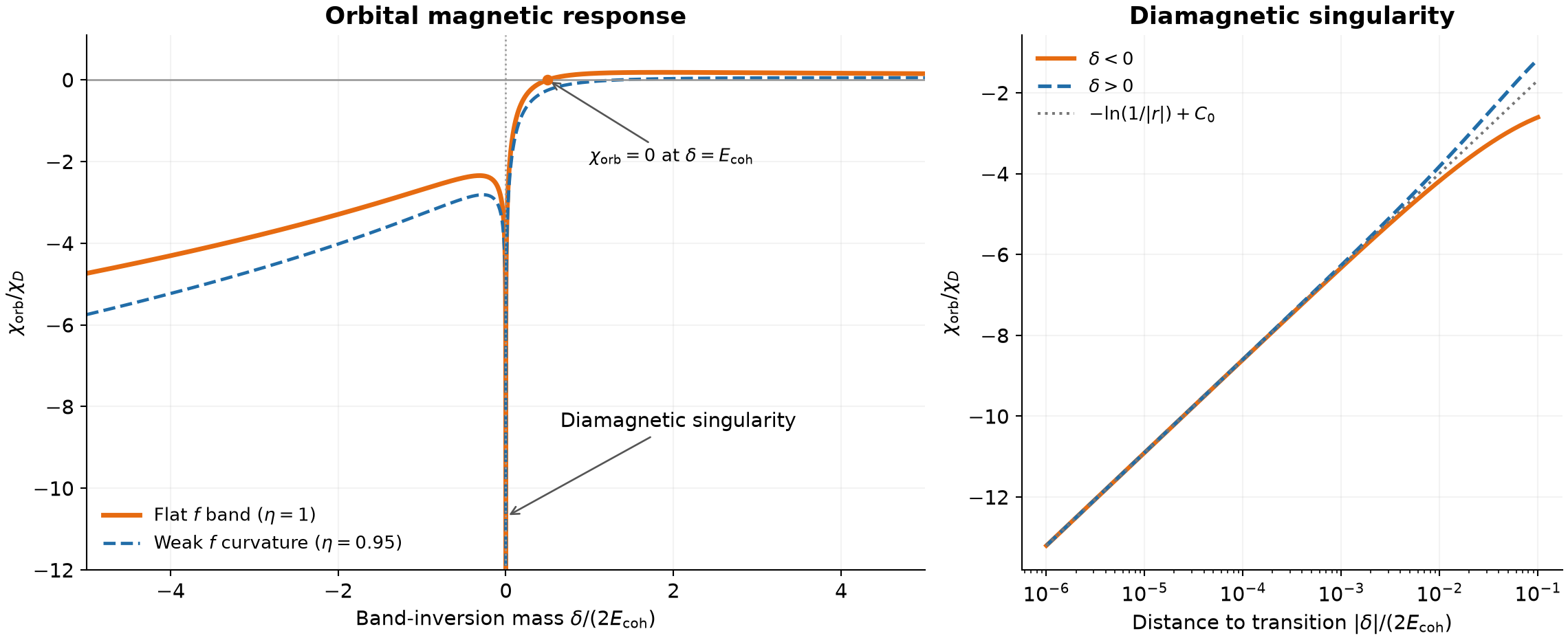}
\caption{Calculated zero-temperature orbital susceptibility of the continuum model, normalized by $\chi_D=\mu_0e^2a/(6\pi^2\hbar^2)$. Left: the flat-$f$ result ($\eta=1$) has a negative logarithmic singularity at the inversion and a small paramagnetic region for $\delta>E_{\rm coh}$. The dashed curve shows $\eta=0.95$, corresponding to an opposite-sign $f$ curvature $\alpha_f/\alpha_c\simeq-0.0256$; $a$ and $B$ are held fixed for this comparison. Right: the flat-$f$ curves on both sides approach $-\ln(1/|r|)+C_0$, with $C_0$ chosen to match the small-positive-$r$ curve. The singularity is clipped in the left panel. Both curves assume insulating band occupations and are not self-consistent mixed-valence tuning trajectories.}
\label{fig:chiTKI}
\end{figure*}

Figure~\ref{fig:chiTKI} plots  Eq.~\eqref{eq:tki-orbital-scaling}. 
The paramagnetic response is sensitive to $f$ dispersion. In fact, at large positive $r$,
\begin{equation}
\mathcal X(r,\eta)\sim\frac{\pi(6\eta^2-5)}{8\sqrt r}.
\end{equation}
Its asymptotic sign changes at $|\eta|=\sqrt{5/6}$. The regular magnetic response therefore contains information about the band curvatures that is absent from the dielectric response. Interband orbital paramagnetism also has a geometric interpretation: Pi\'echon \textit{et al.} related the orbital susceptibility of two-band models to the quantum metric and demonstrated a strong paramagnetic contribution in a flat-band model~\cite{Piechon2016}. 

In the vicinity of the topological phase transition, the integrand of  \eqref{eq:tki-orbital-scaling} diverges as $-1/x$ for x in the interval $|r|\ll x\ll1$ contributes, giving rise to a logarithmic term that diverges for $|r|\rightarrow 0 $. Consequently, we recover the established logarithmic orbital diamagnetic singularity of three-dimensional Dirac electrons~\cite{Koshino2016}, here with the band-inversion mass providing the infrared cutoff:
\begin{equation}
\boxed{\chi_{\rm orb}^{\rm sing}
=-\frac{\mu_0e^2a}{6\pi^2\hbar^2}
\log\frac{E_{\rm UV}}{|\delta|}.}
\label{eq:tki-orbital-log}
\end{equation}
on both sides of the topological phase transition. 
 Together with Eq.~\eqref{eq:tki-log}, the singular part of the magnetic susceptibility can be written
\begin{equation}
\chi_{\rm orb}^{\rm sing}
=-\frac{v_D^2}{c_0^2}\delta\varepsilon_{\rm sing},
\qquad v_D=\frac a\hbar.
\end{equation}
The small ratio of quasiparticle and vacuum light velocities suppresses the magnetic response relative to the dielectric enhancement. This relation concerns the logarithmic terms, not the full susceptibilities away from criticality.

The inverted-side limit supplies an independent check. For $r\to-\infty$, $\mathcal I(r)\sim1/\sqrt{-r}$, and hence
$
\mathcal X(r,1)\sim-2\sqrt{-r}$.
Using $k_0=\sqrt{-\delta/B}$ and $B=\hbar^2/(4m_c)$ we 
recover the limiting conduction-band Landau result obtained in Sec. III
\begin{equation}
\chi_{\rm orb}\longrightarrow
-\frac{\mu_0e^2k_0}{12\pi^2m_c}, \qquad\qquad (r\rightarrow -\infty)
\end{equation}

Equations~\eqref{eq:tki-orbital-radial}--\eqref{eq:tki-orbital-scaling} give the orbital response of the continuum quasiparticle model. The logarithmic divergence in Eq.~\eqref{eq:tki-orbital-log} is the known three-dimensional Dirac diamagnetic singularity discussed by Koshino and Hizbullah~\cite{Koshino2016}, recovered here as the hybridized bands approach inversion. Our calculation places this established low-energy behavior within the Kondo-insulator quasiparticle description and compares it with the dielectric response. Along a mixed-valence tuning path, the model parameters must be supplied by the lattice saddle-point equations and the global insulating-gap condition. The calculation omits nonuniversal lattice contributions and the Zeeman and Van Vleck responses.

\section{Conclusions and Outlook}

We have shown how the  mean-field theory of the Kondo lattice can be used to derive the dielectric constant and diamagnetic susceptibility of both conventional, and topological Kondo insulators.  In a conventional Kondo insulator, 
the key result is an enhanced dielectric constant
\begin{equation}
\varepsilon_r(0)-1=\frac{2}{3}\frac{\omega_p^2}{\Delta_g^2},
\label{eq:main-dielectricX}
\end{equation}
which scales with the squared ratio of the conduction plasma frequency to the optical hybridization gap $\Delta_g=2V$.

\begin{figure}
    \centering
    \includegraphics[width=\columnwidth]{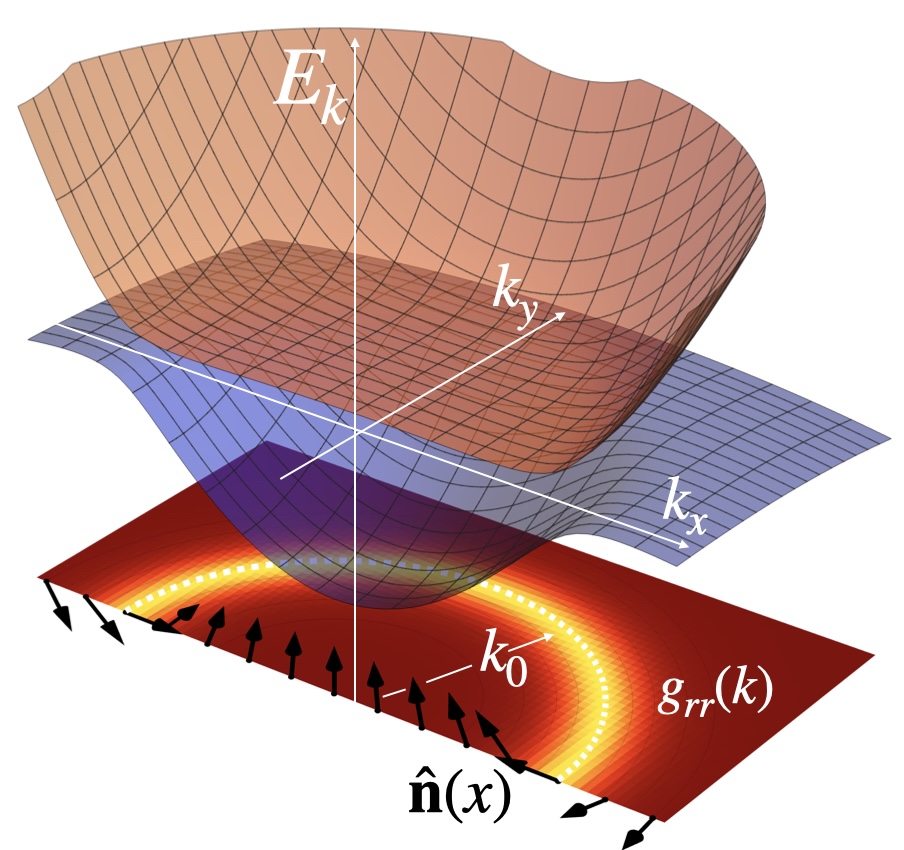}
    \caption{Schematic showing contour plot of radial quantum geometry in a topological Kondo insulator, showing the concentration of radial quantum geometry $g_{rr}(k)= \frac{1}{2}\partial_r {\bf \hat n}\cdot \partial_r {\bf \hat n}$ at the location $k_0$ of the Fermi surface of the original conduction sea.  The momentum-space domain wall in the normalized d-vector $ {\bf \hat n}(k)$ is illustrated below.  }
    \label{fig:placeholder}
\end{figure}
Ths analytic result builds on early calculations for renormalized band-structures~\cite{Skinner2019}.  

The quantum-geometric interpretation of the dielectric response applies equally to conventional and topological Kondo insulators. For a real, local hybridization, the conventional Hamiltonian for either spin is $h_{\mathbf k}=d_0\mathbb1+\mathbf d_{\rm KI}\cdot\boldsymbol\tau$, whereas the topological Hamiltonian uses the four anticommuting matrices of Eq.~\eqref{eq:tki-hamiltonian}. Their respective $d$-vectors are
\begin{align}
 \mathbf d_{\rm KI}(\mathbf k)&=(V,0,M_{\mathbf k}),\nonumber\\
 \mathbf d_{\rm TKI}(\mathbf k)&=
 (V\phi_x,V\phi_y,V\phi_z,M_{\mathbf k}),
 \label{eq:conclusion-d-vectors}
\end{align}
where $
 M_{\mathbf k}=\frac{1}{2}{\epsilon_c(\mathbf k)-\epsilon_f(\mathbf k)},$ and 
 $E_{\mathbf k}=|\mathbf d(\mathbf k)|$.
For the conventional Kondo insulator, $M_{\mathbf k}=0$ at the Fermi surface of the conduction band so the $\mathbf n$ vector rotates along a a semicircular ring between the north and south-pole of d-space; by contrast, near the topological band inversion, $\mathbf d_{\rm TKI}=(ak_x,ak_y,ak_z,\delta+Bk^2)$, and the d-vector topologically encloses an entire four-sphere. 
The quantum metric 
\begin{equation} \label{eq:conclusion-metric}
g_{ij}(\bk) = \frac{1}{2}\partial_i\mathbf n\cdot\partial_j\mathbf n=\operatorname{Re}\sum_{a=1}^{2}\langle\partial_i u^-_{\bk a}|(1-P^-_{\bk})|\partial_j u^-_{\bk a}\rangle
\end{equation}
(see Appendix \ref{AppBx}), where $\mathbf n = {\mathbf d}(\bk)/|{\mathbf d}(\bk)|$, sets
the dielectric response as an inverse-energy weighted average \eqref{eq:tki-dielectric-trace}~\cite{Komissarov2024,Onishi2025}.
\begin{equation}
\delta\varepsilon_{ij}
=\frac{e^2}{\varepsilon_0}\int_{\mathbf k}
\frac{g_{ij}(\bk)}{E_{\bk}}.
\label{eq:tki-dielectric-traceq}
\end{equation}

For constant $V$ in the conventional model, the geometric content is particularly transparent:
\begin{equation}
 g_{ij}^{\rm KI}(\mathbf k)=
 \frac{V^2\,\partial_iM_{\mathbf k}\,\partial_jM_{\mathbf k}}
 {2(V^2+M_{\mathbf k}^2)^2}.
 \label{eq:conclusion-ki-metric}
\end{equation}
The metric measures the rapid rotation of the occupied orbital character through the avoided crossing $M_{\mathbf k}=0$ in the vicinity of the unhybridized conduction Fermi surface. Its characteristic momentum width is $V/|\boldsymbol\nabla M|$. The topological model contains the additional angular texture of the odd-parity hybridization. Thus a large quantum metric near the hybridization gap, amplified by the inverse-energy weight in the dielectric response, is generic feature of Kondo insulators which does not require nontrivial band topology.

Our extension of these calculations to a topological Kondo insulator takes into the account of band crossing between the conduction and f-bands at the high symmetry point. 
Using a mixed-valence formulation we find that the dielectric constant can be written in the scaling form
\begin{equation}
\boxed{\delta\varepsilon
=\frac{\omega_p(k_0)^2}{\Delta_g(k_0)^2}
\,\mathcal G\!\left(\frac{\delta}{T_K}\right),
\qquad \delta<0,}
\label{eq:tki-dielectric-crossover}
\end{equation}
where
\begin{equation}
\mathcal G(r)\sim
\begin{cases}
\frac{2}{3}, & r\to-\infty,\\[2pt]
\displaystyle\frac{1}{2\sqrt{-r}}\ln\frac1{|r|},
& r\to0^-.
\end{cases}
\end{equation}
giving rise to an additional logarithmic divergence  at the topological phase transition. 
We have also calculated the diamagnetic susceptibility 
of the Kondo and topological Kondo insulator. In the conventional parabolic-band limit, the diamagnetic susceptibility of the Kondo insulator  reduces to the conduction-band Landau diamagnetic susceptibility despite the enhanced dielectric constant. Near a band inversion, the continuum model recovers the known Dirac orbital diamagnetic singularity~\cite{Koshino2016} and yields logarithmic electric and orbital responses whose leading singular terms obey $\chi_{\rm orb}^{\rm sing}=-(v_D/c_0)^2\delta\varepsilon_{\rm sing}$. These results describe the quasiparticle model with insulating occupations; a material-specific mixed-valence tuning trajectory additionally requires a self-consistent lattice solution. The quantum-metric interpretation builds on the earlier geometric theory of dielectric response~\cite{Komissarov2024,Onishi2025}.

There are  two additional points which deserve mention: 
\begin{itemize}
\item We have calculated assuming longitudinal and transverse
responses are the same, a perfectly
reasonable assumption for conventional insulators. However, the observation of De Haas–Van Alphen oscillations in topological Kondo insulators\cite{Tan2015,hartstein2018,Liu2018,Xiang2018} raises the interesting question of whether, in the presence of hidden
underlying correlations, it might be possible to develop an anomalous dielectric with an insulatoting longitudinal response but a metallic transverse response. Bulk subgap ac conduction in \smb\ has already been observed~\cite{Laurita2016,Laurita2018}. The distinction between insulating dc transport and finite ac absorption does not itself establish a difference between longitudinal and transverse responses, but motivates further low-frequency optical measurements to test the proposed behavior. 

\item It would also be interesting to measure the optical conductivity through the
topological phase transition from trivial insulator, via Dirac
metal, to topological insulator to detect the divergent dielectric response at the topological phase transition.

\end{itemize}
\vskip 0.2in

\begin{acknowledgments}
This work was carried out at Rutgers University, supported by Office of Basic Energy Sciences, Materials Sciences and Engineering Division, U.S. Department of Energy (DOE) under Contract DE-FG02-99ER45790 (PC, AW) and by an Abrahams postdoctoral fellowship at the Rutgers Center for Materials Theory(PV). Generative AI was used to complete the integrals for the dielectric constant and diamagnetic susceptibility of a topological Kondo insulator.  
\end{acknowledgments}

\appendix

\begin{widetext}
  
\section{Calculation of the trace for the topological dielectric constant}\label{AppA}

In this section, we evaluate the velocity trace ${\rm Tr}[P_-v_iP_+v_j]$ that appears in equation \eqref{eq:tki-interband}. We recall from equation \eqref{eq:tki-velocity} that the matrix velocity operator takes the form 
\begin{equation}
 v_i=\partial_i{\cal H}=(\partial_i d_0)\mathbb1
 + (\partial_i \bm{d})\cdot \bm{\gamma}.
\label{eq:tki-velocityX}
\end{equation}
where $\bm{d} = (V \vec \phi_{\bk}, M_{\bk})$ and $|\bm{d}_{\bk}| = E_{\bk} = \sqrt{(V\phi_{\bk})^2 + M_{\bk}^2}$. 
The identity component of the velocity $(\partial_i d_0)\mathbb1$ has no interband matrix element so we can eliminate this term from the trace and write
\beq
{\rm Tr}[P_-v_iP_+v_j] = {\rm Tr}\left[
\left(\frac{1}{2} - \frac{\bm{d}\cdot \bm{\gamma}}{2E_{\bk}}\right)(\partial_i\bm{d}\cdot \bm{\gamma})
\left(\frac{1}{2} + \frac{\bm{d}\cdot \bm{\gamma}}{2E_{\bk}}\right)(\partial_j\bm{d}\cdot \bm{\gamma})
\right]
\eeq
Using $\Tr(\gamma_a\gamma_b)=4\delta_{ab}$, 
and $\Tr[\gamma_a\gamma_b\gamma_c\gamma_d] = 4[ \delta_{ab}\delta_{cd} - \delta_{ac}\delta_{bd} + \delta_{ad}\delta_{bc}]$, the relevant terms in this long trace are
\beq\label{trace1}
\frac{1}{4}\left((\partial_i\bm{d}\cdot \bm{\gamma})
(\partial_j\bm{d}\cdot \bm{\gamma})
\right] = \partial_i \bm{d}\cdot \partial_j \bm{d}
\eeq
and
\beq\label{trace2}
 - \frac{1}{4E_{\bk}^2}{\rm Tr}\left[
\bm{d}\cdot \bm{\gamma}(\partial_i\bm{d}\cdot \bm{\gamma})
\bm{d}\cdot \bm{\gamma}(\partial_j\bm{d}\cdot \bm{\gamma})
\right]= -2 \frac{(\bm{d}\cdot \partial_i\bm{d})(\bm{d}\cdot \partial_j\bm{d})}{E_{\bk}^2}+ (\partial_i\bm{d}\cdot \partial_j\bm{d})
\eeq
where we have used $\bm d^2 = E_{\bk}^2$. Now differentiating 
$\bm d^2 = E_{\bk}^2$, we obtain $\partial_i\bm{d}\cdot \bm{d}= E_{\bk}\partial_i E_{\bk}$, so 
combining \eqref{trace1}
and \eqref{trace2}, we obtain 
\bea
{\rm Tr}[P_-v_iP_+v_j]= 2 ( \partial_i\bm{d}\cdot \partial_j\bm{d} - \partial_i E_{\bk}\partial_j E_{\bk}).
\eea
\section{Relationship of the quantum metric to the derivative of the d-vector}
\label{AppBx}

Here, for completeness, we rederive the relationship between the quantum metric and the spatial variation of the normalized d-vector $ {\mathbf n} = \bm{d}/|\bm{d}|$ in the Hamiltonian $H = d_0(\bk) \mathbb1 + \bm{d}(\bk)\cdot \bm{\Gamma}$, 
used in Refs.~\cite{Komissarov2024,Onishi2025} and shown in Eq.~\eqref{qmetric}. The metric follows from the geometry of quantum states introduced by Provost and Vall\'ee~\cite{ProvostVallee1980}; its relation to polarization fluctuations and localization is developed in Ref.~\cite{Souza2000}. In our occupied-doublet convention, 
\begin{equation}\label{qmetricx}
g_{ij}(\bk) = \frac{1}{2}\partial_i\mathbf n\cdot\partial_j\mathbf n=\operatorname{Re}\sum_{a=1}^{2}\langle\partial_i u^-_{\bk a}|(1-P^-_{\bk})|\partial_j u^-_{\bk a}\rangle.
\end{equation}   
For a single occupied state, the following Fubini--Study construction gives its metric; summing over occupied states gives the traced metric above. The Fubini--Study line element between two Bloch states is given by 
\begin{equation}
    ds^2  = 1 - \vert \langle u^{-}_{\bk + d{\bk}}\vert u^-_{\bk}\rangle^2
\end{equation}
If we expand this to quadratic order in $\delta k_i$, we obtain
\begin{align}\label{met1}
ds^2 &= 1 - \left |  \left( \langle u^-_{\bk}\vert + d k_i \langle \partial_i u_{\bk}^-\vert + \frac{1}{2} dk_i dk_j \langle \partial_{ij}^2 u_{\bk}^-\vert\right)
\vert u_{\bk}\rangle
\right| ^2\cr
&= dk_idk_j \left[
\langle \partial_i u_{\bk}^-\vert u_{\bk}\rangle \langle u_{\bk}^-
\vert \partial_j u_{\bk}^-\rangle + \frac{1}{2}
\bigl(
\langle \partial^2_{ij} u_{\bk}^- \vert u_{\bk}^-\rangle + \langle u_{\bk}^-\vert \partial_{ij}^2 u_{\bk}^-\vert \bigr)
\right].
    \end{align}
    By differentiating $\langle u_{\bk}^-\vert u_{\bk}^-\rangle = 1$ twice with respect to momentum, we obtain
    \begin{equation}
        \langle \partial_{ij}^2 u_{\bk}\vert u_{\bk}\rangle + \langle \partial_i u_{\bk}\vert \partial_{j}u_{\bk}\rangle + \langle \partial_j u_{\bk}\vert \partial_{i}u_{\bk}\rangle  
        + \langle u_{\bk} \vert \partial^2_{ij}u_{\bk}\rangle = 0
                \end{equation}
                from which we can rewrite \eqref{met1} as
                \begin{align}
                    ds^2 &= dk_idk_j \left[
\langle \partial_i u_{\bk}^-\vert u_{\bk}\rangle \langle u_{\bk}^-
\vert \partial_j u_{\bk}^-\rangle - \frac{1}{2}
\bigl(
\langle \partial_{i} u_{\bk}^- \vert \partial_{j} u_{\bk}^-\rangle + \langle \partial_{j} u_{\bk}^- \vert \partial_{i} u_{\bk}^-\rangle
\bigr)
\right]\cr
&=dk_idk_j {\rm Re}\biggl[
\langle \partial_i u_{\bk}^-\vert \biggl(1 -
\overbrace{\vert u_{\bk}^-\rangle\langle u_{\bk}^-\vert}^{P_{\bk}^-} \biggr)
\vert  \partial_j u_{\bk}^-\rangle 
\biggr] = dk_i dk_j g_{ij}(\bk)
                \end{align}    
where $P_{\bk}^-$ is the projector into the filled valence band, from which we obtain 
\begin{equation}\label{met3}
    g_{ij}(\bk) = {\rm Re}\biggl[
\langle \partial_i u_{\bk}^-\vert \left(1-P_{\bk}^- \right)
\vert  \partial_j u_{\bk}^-\rangle 
\biggr].
\end{equation}
Now by expanding the derivative of the projectors as follows 
\begin{align}\label{met4}
    {\rm Tr}\biggl[\partial_i P^-_{\bk} \partial _j P^- _{\bk}\biggr]&= 
    {\rm Tr}\biggl[ \left( \vert \partial_i u_{\bk}^-\rangle \langle u_{\bk}^- \vert + \vert u_{\bk}^- \rangle \langle \partial_i u_{\bk}^-\vert
    \right)\left( \vert \partial_j u_{\bk}^-\rangle \langle u_{\bk}^- \vert + \vert u_{\bk}^- \rangle \langle \partial_j u_{\bk}^-\vert
    \biggr)
        \right],\cr
        &= \biggl[ \langle u_{\bk}^- \vert \partial_i u_{\bk}^- \rangle \langle u_{\bk}^- \vert \partial_j u_{\bk}^- \rangle + \langle \partial _ju_{\bk}^- \vert u_{\bk}^- \rangle \langle \partial_i u_{\bk}^-\vert u_{\bk}^- \rangle + 2\langle \partial_j u_{\bk}^- \vert \partial_i u_{\bk}^-\rangle 
                \biggr],
    \cr
    &= 2 \biggl[
    - \langle \partial _i u_{\bk}^- \vert u_{\bk}^- \rangle \langle u_{\bk}^- \vert \partial _j u_{\bk}^- \rangle + \langle \partial_j u_{\bk}^- \vert \partial_i u_{\bk}^- \rangle
    \biggr],\cr 
     &= 2 \langle \partial _i u^-_{\bk} \vert \biggl(1 - P_{\bk}^-\biggr)\vert \partial _j u_{\bk}^-\rangle,
\end{align}
so that from \eqref{met4} we can relate the quantum metric to the derivative of the projectors
\begin{equation}
g_{ij}(\bk) = \frac{1}{2} {\rm Re}{\rm Tr}\biggl[\partial_i P^-_{\bk} \partial _j P^- _{\bk}\biggr]
    \end{equation}
Finally, rewriting the projector in terms of the normalized d-vector, $P^-_{\bk} = \frac{1}{2}\left[1 - {\mathbf n}\cdot \bm{\Gamma}\right]$, we recover  \eqref{qmetricx}
\begin{align}
g_{ij}(\bk) &= \frac{1}{2}    {\rm Re}{\rm Tr} \biggl[ \frac{-\partial_i\bm n\cdot\bm\Gamma}{2}
\frac{-\partial_j\bm n\cdot\bm\Gamma}{2}
\biggr]\cr 
&= \frac{1}{8} \partial _i n^a \partial_j n^b{\rm Tr} \biggl[  \Gamma^a\Gamma^b\biggr]\cr 
&= \frac{1}{2}\left(\partial_i \bm{n}\cdot \partial_j\bm{n}\right)
\end{align}

\section{Simplification of  dielectric constant in continuum limit}
\label{App2}
 We start with \eqref{eq:tki-dielectric-trace},
 \begin{equation}
\boxed{\delta\varepsilon_{ij}
=\frac{e^2}{2\varepsilon_0}\int \frac{d^3k}{(2\pi)^3}
\frac{\partial_i\mathbf d\cdot\partial_j\mathbf d
-(\partial_iE)(\partial_jE)}{E^3}.}
\label{eq:tki-dielectric-tracex}
\end{equation}
where in the continuum approximation, 
\begin{equation}
\mathbf d=(ak_x,ak_y,ak_z,\delta+Bk^2),
\qquad E^2=\mathbf  d^2 = a^2k^2+(\delta+Bk^2)^2,
\end{equation}
Taking derivatives, we obtain
\begin{eqnarray}
    \partial_i d_{\alpha}&=&  \delta_{i\alpha }a +2 B k_i\delta_{\alpha 4},\cr
    \partial_i E &=& \frac{k_i}{E}(a^2 + 2 B M),
\end{eqnarray}
 where $ M = \delta + Bk^2$.
Substituting these into \eqref{eq:tki-dielectric-tracex}, we obtain
\begin{equation}
\delta \epsilon_{ij} = \frac{e^2}{4 \pi^2 \epsilon_0}
\int dk \frac{k^2}{E^2}\frac{d\Omega}{4\pi}\left[\delta_{ij} a^2+ k_ik_j \left(4 B^2 - \frac{(a^2 + 2 B M^2)^2}{E^2}\right)\right].
\end{equation}
Carrying out the angular average, we obtain $\delta \epsilon_{ij} = \delta \epsilon \delta_{ij}$, where
\begin{equation}
\delta \epsilon = \frac{e^2}{4 \pi^2 \epsilon_0}
\int dk \frac{k^2}{E^2}\overbrace{
\left[a^2+ \frac{k^2}{3} 
\left(4 B^2 - \frac{(a^2 + 2 B M^2)^2}{E^2}\right)
\right]}^{{\cal A}(k)}.
\end{equation}
Simplifying the integrand as follows
\begin{eqnarray}
    3E^{2}{\cal A}(k)&=& 
\left[
    E^2 (3 a^2+ 4 B^2 k^2) - k^2 (a^2 + 2B M)^2
    \right]\cr
&&\cr
&=& 
\left[
    (a^{2}k^{2}+ M^{2}) (3a^{2}+4 B^2 k^2) - k^2 (a^2 + 2B M)^2
    \right]\cr
&&\cr
&=& a^{2}\left[2 a^{2}k^{2}+3M^{2}+ 4 B^{2} k^{4}-4BMk^{2}
    \right]\cr
&&\cr
&=& a^{2}\bigl[2 \overbrace {(a^{2} k^{2}+ M^{2})}^{E^{2}}+(2 B k^{2}-M)^{2}
    \bigr]\cr
&&\cr
&=& a^{2}E^{2}\left[2 +\frac{(\delta - B k^{2})^{2}}{E^{2}}
    \right],
\end{eqnarray}
we obtain \eqref{eq:tki-radial}
\begin{equation}
\delta\varepsilon
=\frac{e^2a^2}{12\pi^2\varepsilon_0}
\int_0^\Lambda dk\,k^2
\left[\frac{2}{E^3}+\frac{(\delta-Bk^2)^2}{E^5}\right].
\label{eq:tki-radialx}
\end{equation}
\end{widetext}

\bibliography{dielec,combined7}

\end{document}